\documentclass[submission,copyright,creativecommons]{eptcs}
\usepackage{iftex}

\ifpdf
  \usepackage{underscore}         % Only needed if you use pdflatex.
  \usepackage[T1]{fontenc}        % Recommended with pdflatex
\else
  \usepackage{breakurl}           % Not needed if you use pdflatex only.
\fi

\usepackage{keytheorems}
\newkeytheorem{theorem}[style=definition]
\newkeytheorem{corollary}[style=definition, sibling=theorem]
\newkeytheorem{definition}[style=definition, sibling=theorem]
\newkeytheorem{lemma}[style=definition, sibling=theorem]
\newkeytheorem{example}[style=definition, sibling=theorem]
\newkeytheorem{remark}[style=definition, sibling=theorem]

\usepackage{amsmath, amssymb,mathtools}
\DeclareMathAlphabet{\mathcal}{OMS}{cmsy}{m}{n}

\usepackage{graphicx, xspace, color, tcolorbox}
\usepackage{enumitem, tabularray}
\setenumerate{itemsep=0pt, topsep=3pt, leftmargin=1.5em}
\setitemize{itemsep=0pt, topsep=3pt, leftmargin=1.5em}
\usepackage{pifont}
\usepackage{dsfont}
\usepackage{cleveref}

\makeatletter
\g@addto@macro\normalsize{%
  \setlength\abovedisplayskip{6pt plus 2pt minus 2pt}
  \setlength\belowdisplayskip{6pt plus 2pt minus 2pt}
  \setlength\abovedisplayshortskip{0pt plus 2pt}
  \setlength\belowdisplayshortskip{3pt plus 2pt minus 2pt}
}
\makeatother

\newcommand{\ab}[1]{\langle #1 \rangle}

\newcommand{\Cost}{\ensuremath{c}\xspace}
\newcommand{\Da}{\Downarrow}

\newcommand{\EXT}{{\ensuremath{\mathbf{E}^\sigma}}\xspace}

\newcommand{\hoare}[3]{\{#1\} \mathrel{#2} \{#3\}}
\newcommand{\Id}{\ensuremath{\mathsf{Id}}\xspace}

\newcommand{\lang}{\ensuremath{\mathcal{L}}\xspace}
\newcommand{\langp}{\ensuremath{\mathcal{L}^-}\xspace}

\newcommand{\length}[1]{\ensuremath{\mathopen{|\!|} #1 \mathclose{|\!|}}\xspace}

\newcommand{\lra}{\leftrightarrow}

\newcommand{\mbN}{\mathbb{N}}
\newcommand{\mbR}{\mathbb{R}}

\let\oldmodels\models
\renewcommand{\models}{\mathrel{\oldmodels^\sigma}}

\newcommand{\Ops}{\ensuremath{\mathcal{O}}\xspace}
\renewcommand{\phi}{\varphi}

\newcommand{\POST}{{\ensuremath{\mathbf{post}^\sigma}}\xspace}
\newcommand{\post}{{post}}
\newcommand{\PRE}{{\ensuremath{\mathbf{pre}^\sigma}}\xspace}
\newcommand{\pre}{{pre}}

\newcommand{\ra}{\rightarrow}
\newcommand{\RBPDL}{\ensuremath{\textrm{RB-PDL}}\xspace}
\newcommand{\REL}{{\ensuremath{\mathbf{R}^\sigma}}\xspace}
\newcommand{\Res}{\ensuremath{\mathsf{Res}}\xspace}

\newcommand{\Total}{\ensuremath{\mathsf{total}}\xspace}

\usepackage{algorithm,algorithmicx,algpseudocodex}
\algrenewcommand\algorithmicrequire{\textbf{Input:}}
\algrenewcommand\algorithmicensure{\textbf{Output:}}
\algnewcommand{\Initialize}[1]{\State\textbf{Initialize:} #1}
\algnewcommand\True{\textbf{true}\xspace}
\algnewcommand\False{\textbf{false}\xspace}
\newcommand{\algand}{\textbf{and}\xspace}

\usepackage{tikz}
\usetikzlibrary{arrows,calc,patterns,positioning,shapes}
\usetikzlibrary{decorations.pathmorphing}
\tikzset{
modal/.style={>=stealth',shorten >=1pt,shorten <=1pt,auto,
node distance=1.5cm,semithick},
world/.style={circle,draw,minimum size=1cm,fill=gray!15},
point/.style={circle,draw,fill=black,inner sep=0.5mm},
reflexive/.style={->,in=120,out=60,loop,looseness=#1},
reflexive/.default={5},
reflexive point/.style={->,in=135,out=45,loop,looseness=#1},
reflexive point/.default={25},
coil/.style={decorate, decoration={coil,amplitude=4pt,segment length=5pt}},
snake/.style={decorate, decoration={snake}},
zigzag/.style={decorate, decoration={zigzag}},
reflexive above/.style={->,loop,in=120,out=60,looseness=#1},
reflexive above/.default={5},
reflexive below/.style={->,loop,in=240,out=300,looseness=#1},
reflexive below/.default={5},
reflexive left/.style={->,loop,in=150,out=210,looseness=#1},
reflexive left/.default={5},
reflexive right/.style={->,loop,in=30,out=330,looseness=#1},
reflexive right/.default={5},
}
\makeatletter
\tikzset{circle split part fill/.style args={#1,#2}{%
alias=tmp@name, %
postaction={%
insert path={
\Pifextra{%
\Pifpointdiff{\Pifpointanchor{\Pif@node@name}{center}}%
{\Pifpointanchor{\Pif@node@name}{east}}%
\Pifmathsetmacro\insiderad{\Pif@x}
\fill[#1] (\Pif@node@name.base) ([xshift=-\Piflinewidth]\Pif@node@name.east) arc
(0:180:\insiderad-\Piflinewidth)--cycle;
\fill[#2] (\Pif@node@name.base) ([xshift=\Piflinewidth]\Pif@node@name.west) arc
(180:360:\insiderad-\Piflinewidth)--cycle;
}}}}}
\makeatother

\title{Propositional Dynamic Logic for Resource-Bounded Programs
\footnote{This work was initiated in 2025. The first version was completed on 23 June 2026, and a revised version was finalized on 12 October 2026, which is now uploaded here.}
}
\author{
	Xiaolong Liang
	\institute{School of Philosophy\\Shanxi University\\92 Wucheng Road\\030006 Taiyuan, China}
	\email{lianghillon@gmail.com}
	\and
	Y\`{i} N. W\'{a}ng%\orcidID{0000-0002-0650-4993}
	\institute{Institute of Concept and Reasoning\\School of Philosophy and Social Development\\Shandong University\\27 Shanda South Road, 250100 Jinan, China}
	\email{wonease@gmail.com}
}
\def\titlerunning{Propositional Dynamic Logic for Resource-Bounded Programs}
\def\authorrunning{Liang and W\'{a}ng}

\begin{document}
\maketitle
\begin{abstract}
Propositional dynamic logic (PDL) is a prominent modal framework for reasoning about state transitions. While standard PDL constructs programs using regular operations---such as sequential composition, nondeterministic choice, and iteration---various extensions incorporate operators like intersection and converse. In this paper, we first introduce Generalized PDL (GPDL), accommodating arbitrary sets of program operators. We then extend GPDL by introducing Resource-Bounded PDL (\RBPDL), a comprehensive extension that explicitly captures the quantitative costs and non-linear resource dynamics associated with execution. In particular, it natively formalizes strict bounded termination. Finally, we show that the model checking problem for GPDL is decidable in polynomial time relative to a program operator specification oracle (P$^{\sigma}$), and that \RBPDL remains decidable in polynomial time relative to both expression evaluation and specification oracles (P$^{Orc_\theta, \sigma}$).

\paragraph{Keywords}
generalized PDL,
resource-bounded PDL,
model checking,
program verification,
computational complexity
\end{abstract}
\section{Introduction}

Building on Floyd-Hoare logic \cite{Floyd1967, Hoare1969}, Dynamic Logic \cite{Pratt1976} emerged in the 1970s as a formal framework for verifying and reasoning about the control flow and state transitions of programs (such as sequential execution, choices, and loops). Pratt \cite{Pratt1976} conceptualized the system as a first-order modal logic in which programs function as modalities, enabling the logic to articulate assertions regarding both program states and actions that precipitate state transitions. These advancements led to the formulation of Propositional Dynamic Logic (PDL), which focuses specifically on the propositional aspects of programs \cite{FL1977, FL1979}.

Despite its profound expressivity in verifying control flow, standard PDL exhibits some limits: it evaluates programs purely as abstract state transitions, entirely divorced from the physical or computational costs of execution. An inefficient iterative search algorithm and a constant-time hash lookup are logically indistinguishable provided they yield the same deterministic outcome. Furthermore, standard PDL cannot natively assert strict bounded termination, synchronize concurrent processes by measuring path durations, or express non-linear resource trade-offs (such as sacrificing processing time to satisfy a strict memory constraint). As modern software systems and interactive agents increasingly operate under strict Service Level Agreements (SLAs), hardware limitations, and bounded financial budgets, the necessity to logically verify not just \emph{what} a program achieves, but \emph{what it costs to achieve it}, has become paramount.

The necessity of explicit resource tracking has been extensively recognized across various logical frameworks. Formalisms conceptually relevant to this challenge include developments in probabilistic transition systems (e.g., cost supermartingales \cite{CS2013}) and  Probabilistic PDL \cite{Kozen1985}, as well as variants of Separation Logic and amortized resource analysis \cite{Reynolds2002, Atkey2010,BHG2023,HLMGATB2024}, Hoare logics tailored for specific time bounds \cite{Nielson1987,HN2018}, and Quantitative Hoare Logic \cite{CHRS2014,CHS2015}. The explicit tracking of execution costs has also gained significant traction in multi-agent systems and epistemic logic. Foundational works such as Resource-Bounded Alternating-Time Temporal Logic (RB-ATL) \cite{ALNR2010} successfully extend ATL to express what coalitions of agents can achieve given strict physical resource bounds. Complementary research has similarly formalized the dynamics of epistemic attitudes in resource-bounded agents operating under specific financial or computational budgets \cite{BFL2019,DGG2024}. However, while these frameworks successfully capture resource tracking in temporal, epistemic, and distributed contexts, standard PDL still requires an intrinsic extension capable of natively expressing the resource constraints of program execution within its modal structure.

To bridge this theoretical gap, this paper introduces a comprehensive formal framework for resource-bounded program verification. We first establish Generalized PDL (GPDL) in Section~\ref{sec:GPDL}, which abstracts the logic to accommodate an arbitrary set of program operators, formally interpreted via a \emph{specification}. Building upon this structural foundation, we introduce Resource-Bounded PDL (\RBPDL) in Section~\ref{sec:RBPDL}. By redefining program operators not merely as state relations, but as higher-order functions parameterized by resource preconditions and postconditions, \RBPDL natively captures non-linear resource dynamics. We demonstrate its profound expressivity in formalizing strict bounded termination, Nielson-style execution bounds, and novel tiers of strong resource equivalence. Finally, Section~\ref{sec:complexity} studies the computational complexity. We establish that the model checking problem for GPDL is in P$^\sigma$ (polynomial time relative to a \emph{specification oracle}; meaning it exceeds P only when the \emph{specification} of the program operators inherently demands it, as can occur with the Repeat operator or non-regular programs), and that \RBPDL is in P$^{Orc_\theta, \sigma}$ (polynomial time relative to expression and specification oracles; consequently, the problem is solvable in P provided that the resource pre- and postconditions, alongside the fundamental GPDL operator specifications, are computable in polynomial time), ensuring the framework's viability as a practical verification tool. We conclude in Section~\ref{sec:conclusion}.

\section{Generalized PDL}
\label{sec:GPDL}

In this section, we generalize standard PDL to Generalized PDL (GPDL) to natively accommodate arbitrary program operators (including context-free combinations). This serves as the formal foundation for Resource-Bounded PDL, which is introduced in Section~\ref{sec:RBPDL}.

We establish the following pairwise disjoint sets of symbols, utilized throughout both the syntax and semantics: (i) $\Phi_0$: a fixed set of atomic propositions, (ii) $\Pi_0$: a fixed set of atomic programs, and (iii) $\Ops$: a fixed set of program operators.
%\begin{itemize}
%\item $\Phi_0$: A fixed set of atomic propositions;
%\item $\Pi_0$: A fixed set of atomic programs;
%\item $\Ops$: A fixed set of program operators.
%\end{itemize}

\begin{definition}[Language of GPDL]
\label{def:langp}
The syntax of the language of GPDL is generated by the following mutually recursive grammar:
\[
\begin{tabular}{rl@{\quad}l}
Formulas & $(\langp)$: & $A ::= p \mid \neg A \mid (A \wedge A) \mid [\pi] A$ \\
Programs & $(\Pi)$: & $\pi ::=  a \mid O (\pi, \dots, \pi) \mid A?$\\
\end{tabular}
\]
where $p \in \Phi_0$, $a \in \Pi_0$, and $O \in \Ops$. Each program operator $O$ possesses a fixed arity $n \in \mbN$ (with $n \geq 1$), and $O (\pi_1, \dots, \pi_n)$---an operator applied to exactly $n$ constituent programs---constitutes a well-formed compound program. For binary operators, we adopt the standard infix notation $(\pi_1 O \pi_2)$ rather than the prefix form. Standard Boolean connectives (e.g., $\vee$, $\ra$, $\lra$) are derived conventionally.
\qed
\end{definition}

We employ standard Kripke models to evaluate these expressions. A \emph{model} is defined as a tuple $M = (S, R, V)$, where:
(i) $S$ is a \emph{state space} (i.e., a nonempty set of states);
(ii) $R: \Pi_0 \to \wp (S \times S)$ is a transition function mapping each atomic program to a binary relation over $S$; and
(iii) $V: \Phi_0 \to \wp(S)$ is a valuation function assigning a set of states to each atomic proposition.
A \emph{pointed model} is a pair $(M, s)$, where $M$ is a model and $s \in S$ acts as the designated current state.

As in standard PDL, compound programs are generated recursively by applying \emph{program operators} to simpler constituents. Semantically, while an atomic program $a \in \Pi_0$ is evaluated directly via the transition function as $R(a)$, every program operator $O \in \Ops$ requires a dedicated semantic interpretation within the model $M$. We formalize this interpretation through an operator specification.

\begin{definition}[Program Operator Specification in GPDL]
Given a state space $S$, a \emph{GPDL specification} $\sigma$ maps every $n$-ary program operator $O \in \Ops$ to a function of type $\sigma(O): (\wp (S \times S) ) ^n \to \wp (S \times S)$.
\qed
\end{definition}
This specification deterministically yields the transition relation for a compound program strictly based on the transition relations of its constituent input programs.

\begin{example}[Classical Program Operators]
\label{ex:ops}
We formalize several standard program operators, evaluated over a given state space $S$, as follows:
\begin{itemize}
\item \emph{Sequential composition} (denoted $;$): A binary operator where, for any binary relations $R_1, R_2$ on $S$, the relation $(R_1 ; R_2) = \{ (s, t) \mid \exists u \text{ such that } (s, u) \in R_1 \text{ and } (u, t) \in R_2 \}$;

\item \emph{Nondeterministic choice} (denoted $\cup$): A binary operator yielding the set-theoretic union: $(R_1 \cup R_2)$;

\item \emph{Iteration} (denoted $*$, the \emph{Kleene star}): A unary operator where $(R_1)^*$ is the reflexive and transitive closure of $R_1$;

\item \emph{Intersection} (denoted $\cap$): A binary operator yielding the set-theoretic intersection: $(R_1 \cap R_2)$;

\item \emph{Converse} (denoted $^{-1}$): A unary operator reversing the transitions: $(R_1)^{-1} = \{ (s, t) \mid (t, s) \in R_1 \}$;

\item \emph{Complementation} (or \emph{negation} of programs, denoted $\overline{\phantom{n}}$ or $^{\neg}$): A unary operator yielding the set-theoretic complement with respect to the universal relation on $S$: $\overline{R_1} = (S \times S) \setminus R_1$.
\end{itemize}
\end{example}

\begin{definition}[GPDL Satisfaction]
\label{def:gpdl-semantics}
Given a model $M = (S, R, V)$, a state $s \in S$, and a GPDL specification $\sigma$ over $S$, the satisfaction relation $\models$ is defined inductively:
\[
\begin{array}{l@{\; }l@{\;\; }l}
M, s \models p & \iff & s \in V(p) \\
M, s \models \neg A & \iff & \text{not } M, s \models A \\
M, s \models (A \wedge B) & \iff & M, s \models A \text{ and } M, s \models B \\
M, s \models [\pi] A & \iff & \text{for all } t \in S \text{ such that } (s, t) \in \REL(\pi),\  M, t \models A .\\
\end{array}\]
Here, $\REL : \Pi \to \wp(S \times S)$ is the extended transition function for programs, defined recursively as follows:
\begin{itemize}
\item For all atomic programs $a \in \Pi_0$, $\REL(a) = R(a)$;
\item For all $n$-ary program operators $O \in \Ops$ and all programs $\pi_1, \dots, \pi_n \in \Pi$,
\[ \REL( O ( \pi_1, \dots, \pi_n) ) = \sigma(O) ( \REL(\pi_1), \dots, \REL(\pi_n) ); \]
\item For all formulas $A \in \langp$, the test operator yields self-loops restricted to states satisfying $A$:\\
$\REL(A?) = \{ (s, s) \mid M, s \models A \}$.
\qed
\end{itemize}
\end{definition}

\begin{example}[Variants of PDL]
The language introduced in Definition~\ref{def:langp} is parameterized by the set \Ops of program operators. By specifying particular sets of program operators (as defined in Example~\ref{ex:ops}), we recover several well-known variants of PDL:
\begin{itemize}
\item If $\Ops = \{ ;, \cup, * \}$, the resulting logic is standard PDL;
\item If $\Ops = \{ ;, \cup, *, \cap \}$, the resulting logic is PDL with Intersection (IPDL or PDL$^\cap$ \cite{Harel1983, Danecki1985, BV2001, BV2003});
\item If $\Ops = \{ ;, \cup, *, {^{-1}} \}$, the resulting logic is PDL with Converse (CPDL \cite{FL1977, Parikh1978, GM2000});
\item If $\Ops = \{ ;, \cup, *, \cap, {^{-1}} \}$, the resulting logic is PDL with Intersection and Converse (ICPDL \cite{Lutz2005, GLL2007});
\item If $\Ops = \{ ;, \cup, *, \cap, \overline{\phantom{n}} \}$, the resulting logic is Negation PDL (NPDL \cite{Harel1984, LW2005});
\item If $\Ops = \{ ;, \cup, *, O_{a^n b^n} \}$, the resulting logic is PDL augmented with context-free programs (often denoted PDL + $a^\Delta b^\Delta$ in the literature \cite{HPS1981, HPS1982, HPS1983, KP1983}). Here, $O_{a^n b^n}$ is a binary operator whose specification $\sigma$ enforces strictly balanced relational compositions. For any binary relations $R_a$ and $R_b$ over a state space $S$:
\[ 
\sigma(O_{a^nb^n})(R_a, R_b) = \{ (s, t) \in S \times S \mid \exists n \geq 1,\ \exists u \in S.\ (s, u) \in (R_a)^n \text{ and } (u, t) \in (R_b)^n \} 
\]
where $(R)^n$ denotes the standard $n$-fold relational composition of a binary relation $R$. The fact that such context-free execution traces are inherently inexpressible in standard PDL (which allows only regular programs) is widely regarded as folklore, with formal proofs provided in \cite{HS1995,HS1996}.
\qed
\end{itemize}
\end{example}

\section{The Logic \texorpdfstring{\RBPDL}{PDLrb}}
\label{sec:RBPDL}

In this section, we introduce Resource-Bounded Propositional Dynamic Logic (\RBPDL), a formal framework designed to reason about the execution of programs subject to quantitative constraints, such as resource consumption and availability.

Building upon the fixed sets of atomic propositions ($\Phi_0$), atomic programs ($\Pi_0$), and program operators (\Ops) established in Section~\ref{sec:GPDL}, we introduce the following foundational sets:
\begin{itemize}
\item $\Id$: A fixed set of \emph{identifiers} (e.g., $x$, $y$). These are programmer-defined strings that uniquely designate specific program variables or entities.
\item $\Res$: A fixed set of \emph{resource profiles}. We represent \Res as the set of $m$-ary sequences of non-negative real numbers or $\infty$, where $m \in \mbN$ denotes the number of distinct resource types tracked by the system. For any profile $res \in \Res$, the available quantity of the $i$-th resource is denoted $res_i$ (where $1 \leq i \leq m$).
\end{itemize} 

\subsection{Syntax}

%We now formalize the syntax of \RBPDL.

\begin{definition}[Language of \RBPDL]
\label{def:lang}
The language of \RBPDL, denoted \lang, is generated by the syntax:
\begin{enumerate}
\item \emph{Terms}: Classified into four types:
	\begin{enumerate}
	\item Identifiers ($x, y, \dots \in \Id$);
	\item $cost_i$ (for $1 \leq i \leq m$), denoting the accumulated consumption of the $i$-th resource during execution;
	\item $total_i$ (for $1 \leq i \leq m$), denoting the upper bound (total budget) available for the $i$-th resource;
	\item Real numbers ($r \in \mbR$) and $\infty$.
	\end{enumerate}
\item \emph{Atomic mathematical expressions} ($\Theta_0$): Expressions constructed over terms, denoted $\theta$, $\theta_1$, $\theta_2$, etc. These function as the quantitative atomic formulas of \lang. While the framework can accommodate arbitrary higher-order expressions, this paper restricts its focus to standard statements, e.g., $x = 3$, $cost_1 \leq 0.2$, $total_2 > cost_2 + 15$, $\lambda x. (x+1) \in \textnormal{O}(x)$.%
\footnote{This is occasionally denoted as $\lambda x.(x+1) = \textnormal{O}(x)$, meaning the function $x \mapsto x+1$ grows asymptotically at most as fast as $x$. To distinguish it from the program operator $O$ in GPDL, we use the upright letter O for the standard Big O complexity class, which formally designates a set of functions.}
\item \emph{Programs} ($\Pi$): The set $\Pi$ of programs is generated by the grammar: 
\[ \pi ::=  a \mid O (\pi, \dots, \pi) \mid A?\]
where $a \in \Pi_0$, $O \in \Ops$, and $A \in \langp$ (the underlying GPDL language). This set is identical to the one introduced in Definition~\ref{def:langp}.

\item \emph{Formulas} ($\lang$): The set of well-formed \RBPDL formulas is defined inductively as:
\[ \phi ::= A \mid \theta \mid \neg \phi \mid (\phi \wedge \phi) \mid [\pi \triangleright \theta] \phi \mid [\pi, \theta] \phi \]
where $A \in \langp$, $\theta \in \Theta_0$, and $\pi \in \Pi$.
\qed
\end{enumerate}
\end{definition}

\begin{remark}[Two Types of Atomic Propositions]
\label{rem:lang}
The language \lang accommodates two distinct categories of ``atomic propositions'':
\begin{enumerate}
\item \emph{Abstract atomic propositions}: Inherited from GPDL, these are the elements of $\Phi_0$ (e.g., $p$, $q$, $r$);
\item \emph{Quantitative atomic expression}: The mathematical expressions defined in Definition~\ref{def:lang}, belonging to $\Theta_0$. These evaluate specific state variables or resource constraints (e.g., $x = y + 1$ or ``$cost_1$ is even'').
\end{enumerate}
This bifurcation is maintained primarily for backward compatibility. By cleanly distinguishing quantitative mathematical expressions from abstract propositions, we ensure that the language of \RBPDL (\lang) functions as a strict syntactic extension of GPDL (\langp).

From a strictly semantic perspective, however, this division is non-essential. Any abstract proposition could theoretically be encoded as an evaluation over terms. For instance, an abstract proposition $p$ representing a specific environmental state (e.g., ``it is raining'') could be treated simply as an identifier assigned a specific boolean or string value. While collapsing all propositions into the set $\Theta_0$ would streamline the formal definitions of the language and its models, we preserve the twofold structure to maintain clear, intuitive continuity with classical dynamic logic.
\qed
\end{remark}

Before formalizing the semantics of the language in Section~\ref{sec:RB-semantics}, we first illustrate its intuitive meaning through several applied examples.

\begin{example}[Expressivity of Quantitative Constraints]
The integration of resource variables directly into the modal operators enables \RBPDL to express critical system properties that standard PDL cannot natively capture:
\begin{itemize}
\item \emph{Possible termination under strict bounds}: $\ab{ \pi,\ cost_{space} < 10\text{GB} } \phi$. 
This asserts that the program $\pi$ is executable and possesses at least one valid execution path that terminates in a state satisfying $\phi$ while strictly consuming less than 10 GB of memory.
\item \emph{Bounded liveness and responsiveness guarantees}: $[Wait^* \triangleright (cost_{time} \leq t)]\ Granted$.
This enforces a strict Service Level Agreement (SLA): a request must be safely granted within a specific, bounded time window $t$, regardless of the number of non-deterministic waiting cycles executed.
\item \emph{Dynamic loop and iteration counting}: $[\pi^*,\ cost_{step} = n] \phi$.
While one could technically unroll a small, fixed number of steps in standard PDL using repeated sequential composition (e.g., $\pi; \pi; \pi$), it cannot parameterize bounds or natively count iterations. \RBPDL concisely expresses exact iteration counts, verifying that a property holds precisely after a parameterized number of loop cycles $n$.
\qed
\end{itemize}
\end{example}

\subsection{Formal Semantics}
\label{sec:RB-semantics}

\begin{definition}[\RBPDL Models]
Building upon the parameters \Id and \Res, an \RBPDL \emph{model} is a tuple $M = (S, R, \pre, \post, \pre_?, \post_?, \Total, V_{\Phi_0}, V_{\Id})$ where:
\begin{itemize}
\item $S$: State space (a nonempty set of states).

\item $R: \Pi_0 \to \wp (S \times S)$: A transition function mapping each atomic program to a set of directed edges (state transitions).

\item $\pre : \Pi_0 \to S \to (\Res \times \Res) \to \{0, 1\}$: A precondition function for atomic programs. For any $a \in \Pi_0$ and $s \in S$, $\pre(a)(s)$ evaluates the system's total resource profile and the currently consumed resource profile to determine if execution is permissible (yielding $1$) or prohibited (yielding $0$). For example, this function might verify that a system possesses 200 MB of available memory prior to granting execution permission.

\item $\post$: A postcondition function for atomic programs. For every $a \in \Pi_0$, the function $\post(a) : R(a) \to \Res \to \Res$ maps a valid transition and the prior accumulated resource cost to a newly accumulated resource cost following the execution of $a$. For instance, an execution spanning 15 minutes would correspondingly increase the accumulated time cost while reducing the available system memory by 150 MB.

\item $\pre_? : \langp \to S \to (\Res \times \Res) \to \{0, 1\}$: A precondition function for test programs. For any  GPDL formula $A$ and state $s \in S$, it determines whether the system possesses sufficient resources to verify the model checking task $(S, R, V), s \models A$ (in GPDL).

\item $\post_? : \langp \to S \to \Res \to \Res$: A postcondition function for test programs, updating the accumulated resource cost after evaluating the truth of a GPDL formula $A$ at state $s$.

\item $\Total \in \Res$: The static profile representing the absolute maximum resources available to the system.

\item $V_{\Phi_0}: \Phi_0 \to \wp(S)$: A valuation function assigning a set of states to each abstract atomic proposition.

\item $V_{\Id} : S \to \Id \to \mbR$: An evaluation function assigning a real number to each identifier at a given state.
\end{itemize}

A \emph{configuration model} is defined as a triple $(M, s, \Cost)$,  where $M$ is a model, $s \in S$ is the current state, and $\Cost \in \Res$ denotes the current accumulated resource cost.
\qed
\end{definition}

\begin{remark}[Non-linear Resource Dynamics]
The precondition function $\pre(a)(s)$ requires both the absolute limit (\Total) and the currently consumed resources (\Cost) as arguments, rather than relying on a naive vector inequality (e.g., $\Cost_i + a_i \leq \Total_i$). This design natively accommodates complex, real-world resource interactions where distinct resource types can be dynamically traded or substituted. For instance, a system might lack sufficient primary memory for an operation but could proceed by swapping data to a hard drive---thereby satisfying the memory constraint at the explicit expense of increased time consumption. By defining $\pre$ and $\post$ as higher-order mappings rather than static additive operations, \RBPDL captures these non-linear, inter-resource dependencies. The precondition $\pre_?$ and postcondition $\post_?$ for formula testing operate under this same generalized paradigm.
\qed
\end{remark}

\begin{remark}[Extensionality of States]
In this framework, a state $s \in S$ is not uniquely identified by its quantitative identifier valuations. It is entirely possible for two distinct states, $s$ and $t$, to share identical assignments for all variables (i.e., $V_{\Id} (s)(x) = V_{\Id} (t)(x)$ for all $x \in \Id$). This separation arises from our deliberate distinction between quantitative atomic expressions ($\Theta_0$) and abstract atomic propositions ($\Phi_0$), as detailed in Remark~\ref{rem:lang}. A state represents a holistic topological node in the Kripke structure, encompassing both its numerical variable bindings and its abstract logical properties.
\qed
\end{remark}

The expressive power of dynamic logic is historically rooted in its ability to relate program execution to logical assertions. An implicit conceptual foundation of standard PDL is the understanding of programs in terms of preconditions for execution and resulting postconditions. This connection is explicitly formalized in Hoare logic \cite{Hoare1969}. For instance, the Hoare triple $\hoare{\phi}{\pi}{\psi}$ under \emph{partial correctness semantics} dictates that: ``If the assertion $\phi$ holds prior to the initiation of program $\pi$, then the assertion $\psi$ will hold upon its completion (provided $\pi$ terminates).'' In standard PDL, this translates directly to the formula $\phi \ra [\pi] \psi$.
Conversely, under \emph{total correctness semantics}, $\hoare{\phi}{\pi}{\psi}$ asserts that from any state satisfying $\phi$, the execution of $\pi$ is guaranteed to terminate, and $\psi$ will hold upon its completion. Standard PDL cannot natively express this termination guarantee; however, it translates into Looping PDL (LPDL) as the formula $\phi \ra (\mathbf{term(\pi)} \wedge [\pi] \psi)$, where $\mathbf{term(\pi)}$ asserts the termination of $\pi$.%
\footnote{For a comprehensive discussion on non-termination, total correctness, and Looping PDL (LPDL), the reader is referred to \cite[Section~10.6]{HKT2000}. If the logic is interpreted strictly over the class of \emph{well-founded} frames (where termination is structurally enforced), the total correctness triple simplifies back to $\phi \ra [\pi] \psi$. Alternatively, if $\pi$ is constrained to be a strictly \emph{deterministic} program, the translation maps to $\phi \ra \ab{\pi} \psi$ within Deterministic PDL (DPDL).}

Resource-bounded execution requires expanding classical pre- and postconditions to incorporate quantitative constraints. Consequently, \RBPDL generalizes the semantic interpretation of program operators. Rather than merely mapping transition relations, an \RBPDL program operator functions over an enriched structure comprising: (i) the structural transition relation, (ii) a generalized precondition (verifying resource affordability), and (iii) a generalized postcondition (calculating accumulated costs), formalized below.

\begin{definition}[Program Spaces]
The \emph{program space} $\Omega$ over a set $S$ of states is defined as the set:%
\footnote{The function $\pi_\post$ maps every state pair $(s, t)$ and initial resource profile to an updated profile following the execution of $\pi$. For programs involving the Kleene star, this state-based mapping may lack granularity. For example, if executing $a$ cycles between states $s$ and $t$, the program $a^*$ may terminate at $s$ via varying paths (e.g., $\ab{s, t, s}$, $\ab{s, t, s, t, s}$). Under our current definition, these paths yield identical resource profiles by sharing the same endpoints, despite naturally incurring different execution costs. For simplicity, we restrict our focus to this state-based definition. However, the framework inherently accommodates generalization: one could adopt a path-based definition for $\pi_\post$, or map the execution output to a power set of resource profiles to capture non-deterministic costs.}
\[
\big\{(\pi_R, \pi_\pre, \pi_\post)\ \mid\ \pi_R \in \wp(S \times S),\ \ 
\pi_\pre: S {\to} (\Res \times \Res) {\to} \{0, 1\},\ \ 
\pi_\post : \pi_R {\to} \Res {\to} \Res \big\}.
\]
Every triple $(\pi_R, \pi_\pre, \pi_\post) \in \Omega$ is formally referred to as the \emph{extension} of a program.
\qed
\end{definition}

\begin{definition}[Program Operator Specification in \RBPDL]
Given a set $S$ of states, an \emph{\RBPDL specification} $\sigma$ maps every $n$-ary program operator $O \in \Ops$ to a higher-order function of type $\sigma(O): \Omega^n \to \Omega$, where $\Omega$ is the program space over $S$.
\qed
\end{definition}

\begin{definition}[Transitions and Costs for Compound Programs]
\label{def:O}
Given a model\\$M = (S, R, \pre, \post, \pre_?, \post_?, \Total, V_{\Phi_0}, V_{\Id})$ and an \RBPDL specification $\sigma$ over $S$, the \emph{extended transition function} \REL, the \emph{extended precondition function} \PRE, the \emph{extended postcondition function} \POST, and the \emph{program extension function} $\EXT$ are defined recursively for all programs $\pi \in \Pi$ as follows:
\begin{itemize}
\item \emph{Atomic programs}: For every $a \in \Pi_0$, the functions map directly to the foundational model mappings. Thus: $\REL(a) = R(a)$, $\PRE(a) = \pre(a)$, $\POST(a) = \post(a)$, and the extension is defined as the tuple $\EXT(a) = ( \REL(a), \PRE(a), \POST(a) )$;

\item \emph{Compound programs}: For every $n$-ary program operator $O \in \Ops$ and all constituent programs $\pi_1, \dots, \pi_n \in \Pi$, the extension is determined strictly by the specification function:
\[\EXT( O ( \pi_1, \dots, \pi_n) ) = \sigma(O) ( \EXT(\pi_1), \dots, \EXT(\pi_n) ).\]
The individual extended functions for the resulting compound program are subsequently defined as the structural projections of this tuple:
\begin{itemize}
\item $\REL ( O ( \pi_1, \dots, \pi_n ) )$ is the first projection of $\EXT( O ( \pi_1, \dots, \pi_n) )$,
\item $\PRE ( O ( \pi_1, \dots, \pi_n) )$ is the second projection of $\EXT( O ( \pi_1, \dots, \pi_n) )$, and
\item $\POST ( O ( \pi_1, \dots, \pi_n) )$ is the third projection of $\EXT( O ( \pi_1, \dots, \pi_n) )$.
\end{itemize}

\item \emph{Test programs}: For any GPDL formula $A \in \langp$, the structural transition relation $\REL(A ?)$ is evaluated exactly as defined in GPDL (Definition~\ref{def:gpdl-semantics}). The extended quantitative functions rely on the model's formula-testing mappings: $\PRE(A?) = \pre_?(A)$, and for all valid transitions $(s, s) \in \REL(A?)$: 
$\POST(A?)(s, s) = \post_?(A)(s)$.
\qed
\end{itemize}
\end{definition}

\begin{definition}[\RBPDL Satisfaction]
\label{def:RBPDL-sat}
Given a configuration model $(M, s, \Cost)$ where\\$M = (S, R, \pre, \post, \pre_?, \post_?, \Total, V_{\Phi_0}, V_{\Id})$, $s \in S$, and $\Cost \in \Res$, and an \RBPDL specification $\sigma$, the satisfaction relation $\models$ is defined inductively as follows:
\[
\begin{array}{@{}l@{\ }l@{\ }l@{}}
M, s, \Cost \models p &\iff& s \in V_{\Phi_0}(p)
\\
M, s, \Cost \models \theta &\iff& \theta^{M, s, \Cost} \text{ evaluates to true}
\\
M, s, \Cost \models \neg \phi &\iff& M, s, \Cost \not\models \phi
\\
M, s, \Cost \models (\phi \wedge \psi) &\iff& M, s, \Cost \models \phi \text{ and } M, s, \Cost \models \psi
\\
M, s, \Cost \models [\pi \triangleright \theta] \psi &\iff& \text{for all } t \in S: \text{if } (s, t) \in \REL(\pi) \text{ and }\PRE(\pi)(s)(\Total, \Cost) = 1, \text{ then}\\
&&M, s, \POST(\pi)(s, t)(\Cost) \models \theta \text{ and } M, t, \POST(\pi)(s, t)(\Cost) \models \psi
\\
M, s, \Cost \models [\pi, \theta] \psi &\iff& \text{for all } t \in S: \text{if }(s, t) \in \REL(\pi),\ \PRE(\pi)(s)(\Total, \Cost) = 1 \text{ and }\\
&& M, s, \POST(\pi)(s, t)(\Cost) \models \theta, \text{ then } M, t, \POST(\pi)(s, t)(\Cost) \models \psi,
\end{array}
\]
where $\theta^{M, s, \Cost}$ denotes the numerical expression obtained from $\theta$ by evaluating its terms strictly within the current configuration: (i) replacing every identifier $x \in \Id$ with its real value $V_{\Id}(s)(x)$, (ii) replacing every resource consumption variable $cost_i$ with $\Cost_i$, and (iii) replacing every total resource boundary $total_i$ with $\Total_i$.
\qed
\end{definition}

\paragraph*{Dual Modalities}
By standard modal duality, the diamond operators $\ab{\pi \triangleright \theta}$ and $\ab{\pi, \theta}$ are defined as $\neg [\pi \triangleright \theta] \neg$ and $\neg [\pi, \theta] \neg$, respectively, yielding the following existential satisfaction conditions:
\begin{enumerate}
\item \emph{The $\ab{\pi \triangleright \theta}$ operator}. $M, s, \Cost \models \ab{\pi \triangleright\theta} \psi \iff \text{there exists $t \in S$ such that}$:
	\begin{enumerate}
	\item $(s, t) \in \REL(\pi)$,
	\item $\PRE(\pi)(s)(\Total, \Cost) = 1$, and
	\item $M, s, \POST(\pi)(s, t)(\Cost) \models \theta \Longrightarrow M, t, \POST(\pi)(s, t)(\Cost) \models \psi$.
	\end{enumerate}
\item \emph{The $\ab{\pi, \theta}$ operator}. $M, s, \Cost \models \ab{\pi, \theta} \psi \iff \text{there exists $t \in S$ such that}$:
	\begin{enumerate}
	\item $(s, t) \in \REL(\pi)$,
	\item $\PRE(\pi)(s)(\Total, \Cost) = 1$,
	\item $M, s, \POST(\pi)(s, t)(\Cost) \models \theta$ and $M, t, \POST(\pi)(s, t)(\Cost) \models \psi$.
	\end{enumerate}
\end{enumerate}

\subsection{Examples of Resource-Bounded Expressions}

The integration of quantitative resource variables directly into the modal operators enables \RBPDL to express properties that exceed the capacity of standard PDL.

\begin{example}[Quantitative Hoare Logic and Time Bounds]
\label{ex:Nielson}
A resource-bounded Hoare logic, introduced in \cite[Section~10.2]{NN2007} and later analyzed by \cite{HN2018}, incorporates execution time bounds into its assertions. Their triples take the form $\mathtt{\hoare{\phi}{\pi}{e \Da \psi}}$, which formally translates to: ``If the execution of $\pi$ is initiated in a state satisfying $\phi$, then there exists a terminating state satisfying $\psi$ reached within a time cost of O$(\mathtt{e})$.'' Assuming the time dimension is tracked by $cost_t$, this translates natively into \RBPDL as:
\[
\big( \phi \wedge (cost_t = z) \big) \ra \big\langle \pi , (cost_t - z) \in \textnormal{O}(e) \big\rangle \psi,
\]
where the free variable $z$ captures the baseline time cost prior to execution.

As an illustration, consider a program computing a factorial. The resource-bounded Hoare triple:
\[
\mathtt{
\{ x > 0\} \ y:=1; \mathbf{while}\ \neg (x =1)\ \mathbf{do}\ (y:= y * x;\ x := x-1)\ \{x \Da \mathbf{true} \}
}
\]
is natively verified by the following \RBPDL formula:
\[\begin{array}{l}
\big( (x > 0) \wedge(cost_t = z) \big) \ra
\\
\big \langle y:=1; ( (x \neq 1)?; (y:= y \times x;\ x := x-1) )^* ; (x = 1)?,\ (cost_t - z) \in \textnormal{O}(x) \big\rangle \top.
\end{array}\]
Crucially, the Nielson-style triple above is not a strict generalization of standard total correctness, as it only requires \emph{some} terminating path to satisfy the bound. A strict generalization requires that \emph{all} valid executions terminate within the specified bound and satisfy the postcondition. In \RBPDL, this universal total correctness is seamlessly formalized by swapping to the other modality:
\[
\big( \phi \wedge (cost_t = z) \big) \ra \big[ \pi \triangleright (cost_t - z) \in \textnormal{O}(e) \big] \psi.
\]
This asserts that every possible execution of the program initiated from a $\phi$-state is strictly bounded by $\textnormal{O}(\mathtt{e})$ and safely yields $\psi$.
\qed
\end{example}

\begin{example}[Expressing Absolute Termination]
Standard PDL cannot natively express total correctness or guaranteed termination without external looping constructs. This limitation arises because the notion of \emph{guaranteed termination}---where all execution traces of a program are finite---is fundamentally inexpressible in standard PDL. By quantifying over resource dimensions, \RBPDL natively expresses these absolute termination guarantees.

The universal formula
$[\pi \triangleright (cost_t < \infty) ] \top$
asserts that: ``If program $\pi$ is executable in the current state given the available resources, then all its valid execution paths must terminate (i.e., they consume a finite amount of time).''
On the other hand, the existential formula
$ \ab{\pi, (cost_t < \infty) } \top$
asserts that: ``Program $\pi$ is executable in the current state given the available resources, and there exists at least one execution path that successfully terminates.''

Consider the program $\mathtt{y:=1; \mathbf{while}\ \neg (x =1)\ \mathbf{do}\ (y:= y * x;\ x := x-1)}$ from Example~\ref{ex:Nielson}. If $x = 0$ in state $s$, then execution of the program will not terminate. Under standard PDL semantics, $s$ would not have a successor state. In \RBPDL, however, we can construct a model where $s$ transitions to a successor state $t$ via an infinite trace generated by the while loop, thereby incurring an execution time cost of $\infty$.
\qed
\end{example}

\begin{example}[Context-Free Execution Traces]
Because standard PDL relies strictly on regular operations ($;, \cup, *$), it cannot express context-free execution traces, such as the perfectly balanced string $a^n b^n$ for an arbitrary $n \geq 1$. \RBPDL natively bypasses this theoretical barrier by allowing counting.%treating resource dimensions as dynamic pushdown counters.

Assume a profile $\Cost \in \Res$ where $\Cost_a$ and $\Cost_b$ track the respective executions of atomic programs $a$ and $b$. We construct the baseline sequential program $\pi = a^* ; b^*$ using standard regular operators. To assert that a system permits a perfectly balanced execution of $a$ and $b$ that terminates in a state satisfying $\psi$, we evaluate the following formula:
\[ (cost_a = x) \wedge (cost_b = y) \ra \ab{ a^* ; b^* , (cost_a - x = cost_b - y) } \psi \]
Operationally, the regular program $a^* ; b^*$ structurally generates the superset of all possible $a^i b^j$ transitions. However, the quantitative constraint $(cost_a - x = cost_b - y)$ natively filters these paths, isolating exclusively the structural subset where $i = j$. Thus, \RBPDL functionally encodes the non-regular language $a^n b^n$ purely through its native resource-bounded semantics.
\qed
\end{example}

\begin{example}[Tiers of Program Equivalence]
Consider the following two sequential programs:
\begin{align*}
\pi_1:\quad & \mathtt{x := x+1;\  x:= x+2} \\
\pi_2:\quad & \mathtt{x := x+2;\  x:= x+1}
\end{align*}
Although syntactically distinct, $\pi_1$ and $\pi_2$ are classically recognized as equivalent. They not only compute identical state transformations (adding $3$ to $x$) but also incur identical computational costs (two arithmetic operations).

Now, consider two programs computing a sum:
\begin{align*}
\pi_3:\quad & \mathtt{i := 0;\ \mathbf{while}\ i <= n\ \mathbf{do}\ (x := x+i;\  i:= i+1)} \\
\pi_4:\quad & \mathtt{x := x + (n * (n+1)) / 2;\ i := n}
\end{align*}
While $\pi_3$ and $\pi_4$ are equivalent with respect to their abstract input-output mappings, their operational resource profiles diverge drastically. The iterative loop in $\pi_3$ operates in $\textnormal{O} (n)$ time, whereas the closed-form arithmetic in $\pi_4$ operates in $\textnormal{O} (1)$ time. Standard PDL abstracts away execution costs and evaluates $\pi_3$ and $\pi_4$ as logically identical. \RBPDL, however, provides the semantic granularity to formally distinguish between two distinct tiers of program equivalence:
\begin{enumerate}
\item \emph{Functional Equivalence}: Programs yield the exact same state transitions ($\REL(\pi_1) = \REL(\pi_2)$) but may differ in cost or permissibility.
\item \emph{Strong Resource Equivalence}: Programs yield the same state transitions, exhibit identical preconditions, and demonstrably consume the exact same resource profiles across all parallel execution paths ($\EXT(\pi_1) = \EXT(\pi_2)$).
\qed
\end{enumerate}
\end{example}

\section{Computational Complexity}
\label{sec:complexity}

In this section, we study the computational complexity of the model checking problems for both Generalized PDL (GPDL) and Resource-Bounded PDL (\RBPDL).

\subsection{Model Checking GPDL}
\label{sec:mc}

The model checking problem for GPDL is formulated as a formal decision problem: Given a set $\Phi_0$ of atomic propositions, a set $\Pi_0$ of atomic programs, a set $\Ops$ of program operators, a Kripke model $M = (S, R, V)$, a designated state $s \in S$, and a GPDL specification $\sigma$ over $S$, determine whether a given formula $A \in \langp$ is satisfied at the pointed model under $\sigma$, i.e., whether $M, s \models A$.

\subsubsection{Input Size and Oracle Access}
To rigorously establish complexity bounds, we must define the size of the input string encoding the problem. Because GPDL allows for arbitrary program operators in $\Ops$, encoding the full extension of a specification $\sigma$ would require space exponential to the state space. To avoid this artificial blowup, we adopt a standard oracle paradigm: the input string encodes only the finite signatures, the Kripke model, and the formula. The specification $\sigma$ is treated as a computational oracle. Given evaluated relations $R_1, \dots, R_n \subseteq S \times S$, a query to the oracle $\sigma(O)$ deterministically returns the resulting relation in constant time (O$(1)$).

Under this paradigm, assuming a single basic symbol has an encoding length of 1, the total input size is strictly parameterized as follows (where $\length{\cdot}$ denotes encoding length and $| \cdot |$ denotes set cardinality):

\begin{enumerate}
\item Signatures: The finite sets $\Phi_0$, $\Pi_0$, and $\Ops$, with respective encoding sizes $\length{\Phi_0}$, $\length{\Pi_0}$, and $\length{\Ops}$. Specifically, $\length{\Phi_0} = 2 \cdot | \Phi_0 | + 1$, $\length{\Pi_0} = 2 \cdot | \Pi_0 | + 1$, and $\length{\Ops} = 2 \cdot | \Ops | + 1$.
\footnote{The encoding size of a finite set $X$ is $2 \cdot |X| + 1$, accounting for its $|X|$ elements, $|X| - 1$ separating commas, and two enclosing brackets.}

\item Model ($\length{M}$): The encoding size of the model $M = (S, R, V)$ is defined as $\length{M} = \length{S} + \length{R} + \length{V} + 4$ (where the constant $4$ accounts for structural delimiters like parentheses and commas). Specifically:
\begin{itemize}
\item $\length{S} = 2 \cdot |S| + 1$;

\item $\length{R}$ denotes the encoding length of the transition function for atomic programs, calculated as $3 \cdot \length{\Pi_0} + 1 + \sum_{a \in \Pi_0} \length{R(a)} $, where  $\length{R(a)}$ is the encoding length of the set-theoretic representation of the binary relation;

\item $\length{V}$ denotes the analogous encoding length of the valuation function for atomic propositions.
\end{itemize}

\item Designated state: The initial state $s \in S$, requiring an encoding space of $1$;

\item Formula ($\length{A}$): The syntactic length of the formula $A$, defined by its number of grammatical symbols:
	\begin{itemize}
	\item Propositions and Booleans: $\length{p} = 1$, $\length{\neg B} = \length{B} + 1$, and $\length{(A_1 \wedge A_2)} = \length{A_1} + \length{A_2} + 3$;
	\item Modalities: $\length{[\pi] B} = \length{\pi}  + \length{B} + 2$;
	\item Programs: $\length{a} = 1$, $\length{O ( \pi_1, \dots, \pi_n )} = n + 2 + \sum_{i = 1}^n \length{\pi_i}$, and $\length{B?} = \length{B} + 1$.
	\end{itemize}

\item Separators: 5 delimiters (e.g., commas) used to separate the aforementioned components in the tuple.
\end{enumerate}
Consequently, aggregating these components with structural delimiters, the overall size of the input string is strictly defined as:
\[
\text{Input Size} = \length{\Phi_0} + \length{\Pi_0} + \length{\Ops} + \length{M} + | \{s\} | + \length{A} + 5.
\]

\subsubsection{Algorithm and Complexity}
To solve the model checking problem, we introduce a procedure (Algorithm~\ref{alg:val}) that synchronously computes both the truth set of a formula and the extended transition relation of a program. For any string $\xi$ (which may be either a formula $A \in \langp$ or a program $\pi \in \Pi$), we denote the output of the algorithm as $Val (M, \sigma, \xi)$. Specifically, $Val (M, \sigma, A) = \{ x \mid M, x \models A\}$ and $Val (M, \sigma, \pi) = \REL( \pi )$. Once $Val(M, \sigma, A)$ is computed, verifying $M, s \models A$ reduces to a simple O$(|S|)$ membership check: $s \in Val(M, \sigma, A)$.

\begin{algorithm}
\caption{Function $Val$}
\label{alg:val}
\begin{algorithmic}[1]
\Require A model $M = (S, R, V)$, a specification $\sigma$, and a string $\xi$ (either a formula or a program)
\Ensure $\{ x \in S \mid M, x \models A \}$ when $\xi$ is a formula $A$, and $\REL ( \pi )$ when $\xi$ is a program $\pi$

\If{$\xi = p$} \Return $V(p)$

\ElsIf{$\xi = \neg A$} \Return $S \setminus Val(M, \sigma, A)$

\ElsIf{$\xi = (A \wedge B)$} \Return $Val(M, \sigma, A) \cap Val(M, \sigma, B)$

\ElsIf{$\xi = [ \pi ] A$}
\Initialize{$tmpVal \gets \emptyset$}
\ForAll{$x \in S$}
\Initialize{$bool \gets \True$}
\ForAll{$y \in S$}
\If{{$(x, y) \in Val(M, \sigma, \pi)$} \algand { $y \notin Val (M, \sigma, A)$}} $bool \gets \False$
\EndIf
\EndFor
\If{$bool = \True$} $tmpVal \gets tmpVal \cup \{x\}$
\EndIf
\EndFor
\State \Return $tmpVal$ 
\Comment{Yields $\{x \in S \mid \forall y \in S :  (x, y) \in \REL( \pi ) \Rightarrow y \in Val (M, \sigma, A) \}$.}

\ElsIf{$\xi = a$} \Return $R(a)$

\ElsIf{$\xi = O ( \pi_1, \dots, \pi_n )$} \Return $ \sigma ( O ) ( Val(M, \sigma, \pi_1), \dots, Val(M, \sigma, \pi_n) )$

\ElsIf{$\xi = A ?$} \Return $\{ (s, s) \mid s \in Val(M, \sigma, A)\}$
\EndIf
\end{algorithmic}
\end{algorithm}

The computation of $Val(M, \sigma, \xi)$ executes in deterministic polynomial time relative to the oracle $\sigma$. The overarching complexity is bounded by the two most computationally intensive recursive cases:
\begin{enumerate}
\item The modal formula $[\pi] A$: Evaluating this requires two nested loops over the state space $S$. For each of the $|S|^2$ pairs $(x, y)$, the algorithm checks if $(x, y) \in Val( M, \sigma, \pi )$ and $y \in Val(M, \sigma, A)$. Assuming naive set implementations, membership checking takes $\textnormal{O} (|S|^2)$ and $\textnormal{O} (|S|)$ steps respectively, bounding the total time for this step to $\textnormal{O} (|S|^4)$.
\item The compound program $O ( \pi_1, \dots, \pi_n)$: Evaluating an arbitrary program operator requires recursively fetching the relation sets for its constituents and issuing a single query to the oracle $\sigma$. By definition, the oracle reads the $n$ input relations and writes the output relation in $\textnormal{O} (n \cdot |S|^2)$ time.
\end{enumerate}

By structural induction on $\xi$, the algorithm issues at most $\length{\phi}$ recursive calls. Thus, the overall time complexity is $\textnormal{O} (|S|^4 \cdot \length{\xi})$, plus $\textnormal{O} (\length{\xi})$ queries to the oracle $\sigma$, remaining polynomially bounded by the input size relative to the oracles, yielding:

\begin{theorem}\label{thm:mc-GPDL}
The model checking problem for GPDL is decidable in polynomial time relative to the operator specification oracle $\sigma$ (i.e., it is in P$^\sigma$).
\qed
\end{theorem}

Consequently, if the specification oracle $\sigma$ is itself computable in polynomial time—as is the case for classical program operators such as sequential composition, choice, iteration, intersection, converse, and complementation ($\Ops = \{;, \cup, *, \cap, ^{-1}, \overline{\phantom{n}}\}$)—the overarching model checking problem strictly collapses to polynomial time. This follows directly from the well-established complexity-theoretic property that $\text{P}^{\text{P}} = \text{P}$ (cf. \cite[Example~3.6.2]{AB2009}).

\begin{corollary}
The model checking problem for PDL extended with Negation, Intersection, and Converse (NICPDL), as well as all of its syntactically restricted sublogics, is decidable in polynomial time (P).
\qed
\end{corollary}

\subsection{Model Checking \texorpdfstring{\RBPDL}{RB-PDL}}
\label{sec:mc-RB}

We now study the computational complexity of the model checking problem for \RBPDL. The problem is formulated as a formal decision problem: Given finite sets of atomic propositions $\Phi_0$, atomic programs $\Pi_0$, program operators $\Ops$, identifiers $\Id$, and resource profiles $\Res$, alongside an \RBPDL model $M = (S, R, \pre, \post, \pre_?, \post_?, \Total, V_{\Phi_0}, V_{\Id})$, an initial state $s \in S$, an accumulated resource profile $\Cost \in \Res$, and an operator specification $\sigma$, determine whether a given formula $\phi$ is satisfied in the configuration model (i.e., whether $M, s, \Cost \models \phi$).

\subsubsection{Input Size and Oracle Access}

A critical sub-problem in evaluating \RBPDL is determining whether $M, s, \Cost \models \theta$ for an atomic mathematical expression $\theta \in \Theta_0$. Because $\theta$ can encompass arbitrary higher-order mathematical relations, its isolated evaluation could be arbitrarily hard (or even undecidable).

To prevent these external parameters from artificially inflating the complexity of the core logic, we treat both mathematical expression evaluation and operator specification as computational oracles:
\begin{itemize}
    \item \emph{Expression Oracle ($Orc_\theta$):} Given a configuration model $(M, s, \Cost)$ and an expression $\theta$, the oracle evaluates the expression and returns $\{0, 1\}$ in $\textnormal{O} (1)$ query time.
    \item \emph{Specification Oracle ($\sigma$):} Given the constituent extensions of simpler programs, the oracle deterministically returns the compound program extension in constant time.
\end{itemize}

Under this oracle paradigm, assuming a standard $l$-bit floating-point representation for numerical values and vectors of dimension $m$, the total input string size is strictly parameterized by its components (where $\length{\cdot}$ denotes encoding length and $| \cdot |$ denotes set cardinality). We abstract away the concrete calculation of certain components for brevity:

\begin{enumerate}
\item Signatures: The finite sets $\Phi_0$, $\Pi_0$, $\Ops$, and $\Id$. The encoding size of any such finite set $X$ is defined as $\length{X} = 2 \cdot | X | + 1$.
\item Resource Profiles: The encoding length of the finite set of resource profiles $\Res$ is denoted $\length{\Res}$.
\item Formula ($\length{\phi}$): The inductive syntactic length of the formula $\phi$, defined in a similar fashion to the lengths of GPDL formulas (cf. Section~\ref{sec:mc}).
\item Model ($\length{M}$): The encoding size of $M$ is defined as the sum of its structural components: 
    \[ \length{M} = \length{S} + \length{R} + \length{\pre} + \length{\post} + \length{\pre_?} + \length{\post_?} + \length{\Total} + \length{V_{\Phi_0}} + \length{V_{\Id}} + 10 \]
    These components are calculated similarly to their GPDL counterparts, with a necessary adjustment for the test functions $\pre_?$ and $\post_?$. Because the set of all \langp formulas is infinite, we restrict the domain of these functions to ensure a finite encoding string. Let $\Gamma$ be the finite set of \langp formulas explicitly appearing as test formulas within the input formula $\phi$. The functions $\pre_?$ and $\post_?$ are strictly evaluated over the domain $\Gamma$, and their encoding lengths are calculated accordingly.
\item Designated Configuration: The initial state $s \in S$ requires $\length{s} = 1$, and the initial accumulated profile $\Cost \in \Res$ requires $\length{\Cost} = m \cdot l + m + 1$.
\end{enumerate}
Aggregating these components alongside constant structural delimiters, the overall size of the input string is defined as:
\[
\text{Input Size} = \length{\Phi_0} + \length{\Pi_0} + \length{\Ops} + \length{\Id} + \length{\Res} + \length{\phi} + \length{M} + \length{s} + \length{\Cost} + 8.
\]

\subsubsection{Extension Calculation}

To evaluate the satisfiability of \RBPDL formulas, we first introduce a recursive procedure (Algorithm~\ref{alg:EXT-RB}) to compute the extension $\EXT(\pi) = (\REL(\pi), \PRE(\pi), \POST(\pi))$ of any program $\pi \in \Pi$. We denote the output of this procedure as $EXT(M, \sigma, \pi)$.

\begin{algorithm}
\caption{Function $EXT$}\label{alg:EXT-RB}
\begin{algorithmic}[1]
\Require A model $M = (S, R, \pre, \post, \pre_?, \post_?, \Total, V_{\Phi_0}, V_{\Id})$, a specification $\sigma$, and a program $\pi$

\Ensure The program extension $\EXT(\pi)$

\If{$\pi = a$}
	\Return $( R(a), \pre(a), \post(a) )$
\ElsIf{$\pi = O(\pi_1, \dots, \pi_n)$} 
    \Return $\sigma(O)\big(EXT(M, \sigma, \pi_1), \dots, EXT(M, \sigma, \pi_n)\big)$
\ElsIf{$\pi = A?$} 
    \State $R_{A?} \gets \{ (s, s) \mid s \in Val((S, R, V_{\Phi_0}), \sigma, A) \}$
    \State \Return $(R_{A?}, \pre_?(A), \post_?(A))$
\EndIf
\end{algorithmic}
\end{algorithm}

By structural induction on the syntax tree of $\pi$, the computation of $EXT(M, \sigma, \pi)$ executes in deterministic polynomial time relative to the specification oracle $\sigma$. The algorithm issues exactly $\length{\pi}$ recursive calls. Because the base cases return foundational model mappings and the compound case evaluates in constant time via a query to the oracle $\sigma$, the total running time is strictly bounded by a polynomial over the input size.

\subsubsection{Truth Set Evaluation}
To evaluate the satisfiability of a formula $\phi$ across all configurations, we introduce Algorithm~\ref{alg:val-RB}, which computes the truth set $Val_{rb} (M, \sigma, \phi) = \{ (s, \Cost) \in S \times \Res \mid M, s, \Cost \models \phi \}$. Once this set is computed, determining whether $M, s, \Cost \models \phi$ reduces to a simple membership check, $(s, \Cost) \in Val_{rb}(M, \sigma, \phi)$, which requires at most $\textnormal{O} (|S| \cdot |\Res|)$ steps.

\begin{algorithm}[htb]
\caption{Function $Val_{rb}$}\label{alg:val-RB}
\begin{algorithmic}[1]
\Require A model $M = (S, R, \pre, \post, \pre_?, \post_?, \Total, V_{\Phi_0}, V_{\Id})$, a specification $\sigma$ and a formula $\phi$
\Ensure The truth set $\{ (s, \Cost) \in S \times \Res \mid M, s, \Cost \models \phi \}$

\If{$\phi = A$} 
	\Return $\{ (s, \Cost) \mid s \in Val\big((S, R, V_{\Phi_0}), \sigma, A\big) \}$
\ElsIf{$\phi = \theta$} 
	\Return $\{ (s, \Cost) \in S \times \Res \mid Orc_\theta((M, s, \Cost), \theta) = 1 \}$
\ElsIf{$\phi = \neg \psi$} 
	\Return $(S \times \Res) \setminus Val_{rb}(M, \sigma, \psi)$
\ElsIf{$\phi = (\psi \wedge \chi)$} 
	\Return $Val_{rb}(M, \sigma, \psi) \cap Val_{rb}(M, \sigma, \chi)$
\ElsIf{$\phi = [\pi \triangleright \theta]\psi$}
	\Initialize $(R_\pi, \pre_\pi, \post_\pi) \gets EXT(M, \sigma, \pi)$
    \Initialize $tmpVal \gets \emptyset$
    \ForAll{$(s, \Cost) \in (S \times \Res)$}
        \Initialize $bool \gets \mathbf{true}$
        \ForAll{$t \in S$}
            \If{$(s, t) \in R_\pi$ \textbf{and} $\pre_\pi(s)(\Total, \Cost) = 1$}
                \Initialize $\Cost' \gets \post_\pi(s, t)(\Cost)$
                \If{$Orc_\theta((M, s, \Cost'), \theta) = 0$ \textbf{or} $(t, \Cost') \notin Val_{rb}(M, \sigma, \psi)$}
					$bool \gets \mathbf{false}$
                \EndIf
            \EndIf
        \EndFor
        \If{$bool = \mathbf{true}$} 
			$tmpVal \gets tmpVal \cup \{ (s, \Cost) \}$
        \EndIf
    \EndFor
    \State \Return $tmpVal$
    \Comment{Yields $\{ (s, \Cost) \in (S \times \Res) \mid M, s, \Cost \models [\pi \triangleright \theta] \psi \}$.}
\ElsIf{$\phi = [\pi, \theta]\psi$}
    \Initialize $(R_\pi, \pre_\pi, \post_\pi) \gets EXT(M, \sigma, \pi)$
    \Initialize $tmpVal \gets \emptyset$
    \ForAll{$(s, \Cost) \in (S \times \Res)$}
        \Initialize $bool \gets \mathbf{true}$
        \ForAll{$t \in S$}
            \If{$(s, t) \in R_\pi$ \textbf{and} $\pre_\pi(s)(\Total, \Cost) = 1$}
                \Initialize $\Cost' \gets \post_\pi(s, t)(\Cost)$
                \If{$Orc_\theta((M, s, \Cost'), \theta) = 1$ \textbf{and} $(t, \Cost') \notin Val_{rb}(M, \sigma, \psi)$}
					$bool \gets \mathbf{false}$
                \EndIf
            \EndIf
        \EndFor
        \If{$bool = \mathbf{true}$} 
			$tmpVal \gets tmpVal \cup \{ (s, \Cost) \}$
        \EndIf
    \EndFor
    \State \Return $tmpVal$
    \Comment{Yields $\{ (s, \Cost) \in (S \times \Res) \mid M, s, \Cost \models [\pi, \theta] \psi \}$.}
\EndIf
\end{algorithmic}
\end{algorithm}

\subsubsection{Complexity Analysis}
The computation of $Val_{rb} (M, \sigma, \phi)$ executes in deterministic polynomial time relative to the oracles $Orc_\theta$ and $\sigma$. The most computationally intensive phases involve the modalities $[\pi \triangleright \theta]\psi$ and $[\pi, \theta]\psi$.

Evaluating the $[\pi \triangleright \theta]\psi$ modality requires two nested loops over $(S \times \Res)$ and $S$ (the case for $[\pi , \theta] \psi$ is similar). For each evaluation, the algorithm verifies four conditions:
\begin{enumerate}
    \item Transition Validity: $(s, t) \in R_\pi$ requires an $\textnormal{O} (|S|^2)$ membership check against the relation computed by Algorithm~\ref{alg:EXT-RB}.
    \item Precondition Affordability: $\pre_\pi(s)(\Total, \Cost) = 1$ requires an $\textnormal{O} ( \length{\pre_\pi} ) = \textnormal{O} (|S| \cdot |\Res|^2)$ lookup from the computed extension.
    \item Expression Evaluation: $Orc_\theta((M, s, \Cost'), \theta) = 0$ requires an $\textnormal{O} (1)$ query to the expression oracle.
    \item Postcondition Satisfaction: $(t, \Cost') \notin Val_{rb}(M, \sigma, \psi)$ requires an $\textnormal{O} (|S| \cdot |\Res|)$ membership check against the recursively computed truth set.
\end{enumerate}
Because computing the extended program structure $EXT(M, \sigma, \pi)$ via Algorithm~\ref{alg:EXT-RB} is performed exactly once per modality and runs in polynomial time relative to $\sigma$, the overhead for generating $(R_\pi, \pre_\pi, \post_\pi)$ is well within polynomial bounds.

By structural induction on the syntax tree of $\phi$, Algorithm~\ref{alg:val-RB} issues at most $\length{\phi}$ recursive calls. Thus, the total time complexity is polynomially bounded by the input size, operating relative to the two oracles, yielding the following result:

\begin{theorem}
The \RBPDL model checking problem is decidable in P$^{Orc_\theta, \sigma}$ (polynomial time relative to the expression evaluation oracle $Orc_\theta$ and specification oracle $\sigma$).
\qed
\end{theorem}

\begin{corollary}
For any variant of \RBPDL where the evaluation of expressions in $\Theta_0$ and the specification of operators in $\Ops$ can be performed in polynomial time, the model checking problem collapses to P.
\qed
\end{corollary}
 
\section{Discussion}
\label{sec:conclusion}

In this paper, we introduced Generalized PDL (GPDL) and Resource-Bounded PDL (\RBPDL), establishing a universal modal framework to reason about arbitrary program structures and quantitatively constrained execution. By parameterizing programs with higher-order resource functions, \RBPDL transcends the regular-language limitations of classical PDL. We demonstrated that this framework natively captures non-linear resource dynamics and successfully encodes context-free execution traces. Furthermore, we established that the model checking problem for these extended logics remains computationally tractable, strictly falling within polynomial time relative to their respective evaluation oracles.

Our approach naturally intersects with other resource-aware verification paradigms and extensions of PDL. For example, standard PDL has long served as a foundational framework for reasoning about interactive computational processes, inspiring robust extensions into Game Logic \cite{Parikh1983, Parikh1985, HP2007}. We are highly interested in further extending our resource-bounded framework to evaluate the logistical solvency and constraints of strategies in these interactive scenarios. Similarly, Separation Logic \cite{Reynolds2002} extends Hoare logic to reason about shared mutable data structures, an architecture that has been augmented with amortized resource tracking \cite{Atkey2010} and dynamic logic expressions \cite{BHG2023}. Dynamic Logic of Propositional Assignments (DL-PA) \cite{BHT2013} offers another highly tractable framework for modeling localized state changes, leading to relevant developments in propositional resource separation \cite{BHT2021}. Bridging \RBPDL with these paradigms remains a compelling avenue for future research.

Returning to the logical properties of GPDL and \RBPDL themselves, this paper has primarily focused on model checking and expressive semantics, leaving several rich theoretical avenues open for investigation. Key areas for subsequent research include: axiomatization and proof systems, complexity of the satisfiability problems, frame definability and relative expressivity against competing quantitative logics, and syntactic fragments, such as resource-bounded variants of test-free PDL fragments \cite{BP1981}.
\bibliographystyle{eptcs}
\bibliography{main}

@inproceedings{CS2013,
	address = {Berlin, Heidelberg},
	author = {Chakarov, Aleksandar and Sankaranarayanan, Sriram},
	booktitle = {Computer Aided Verification},
	doi = {10.1007/978-3-642-39799-8_34},
	editor = {Sharygina, Natasha and Veith, Helmut},
	isbn = {978-3-642-39799-8},
	pages = {511-526},
	publisher = {Springer Berlin Heidelberg},
	title = {Probabilistic Program Analysis with Martingales},
	year = {2013}}

@article{Kozen1985,
	author = {Dexter Kozen},
	doi = {10.1016/0022-0000(85)90012-1},
	issn = {0022-0000},
	journal = {Journal of Computer and System Sciences},
	number = {2},
	pages = {162-178},
	title = {A probabilistic PDL},
	volume = {30},
	year = {1985}}

@article{HLMGATB2024,
	address = {New York, NY, USA},
	articleno = {313},
	author = {Haselwarter, Philipp G. and Li, Kwing Hei and de Medeiros, Markus and Gregersen, Simon Oddershede and Aguirre, Alejandro and Tassarotti, Joseph and Birkedal, Lars},
	doi = {10.1145/3689753},
	journal = {Proceedings of the ACM Programming Languages},
	month = oct,
	number = {OOPSLA2},
	pages = {1189-1218},
	publisher = {Association for Computing Machinery},
	title = {Tachis: Higher-Order Separation Logic with Credits for Expected Costs},
	volume = {8},
	year = {2024}}

@book{HKT2000,
	author = {David Harel and Dexter Kozen and Jerzy Tiuryn},
	doi = {10.7551/mitpress/2516.001.0001},
	publisher = {The MIT Press},
	title = {Dynamic Logic},
	year = {2000}}

@article{BHT2021,
	author = {Joseph Boudou and Andreas Herzig and Nicolas Troquard},
	doi = {10.1016/j.jlamp.2021.100683},
	issn = {2352-2208},
	journal = {Journal of Logical and Algebraic Methods in Programming},
	pages = {100683},
	title = {Resource separation in dynamic logic of propositional assignments},
	volume = {121},
	year = {2021}}

@inproceedings{BHT2013,
	author = {Balbiani, Philippe and Herzig, Andreas and Troquard, Nicolas},
	booktitle = {2013 28th Annual ACM/IEEE Symposium on Logic in Computer Science},
	doi = {10.1109/LICS.2013.20},
	pages = {143-152},
	title = {Dynamic Logic of Propositional Assignments: A Well-Behaved Variant of PDL},
	year = {2013}}

@incollection{HP2007,
	author = {Wiebe {van der Hoek} and Marc Pauly},
	booktitle = {Handbook of Modal Logic},
	doi = {10.1016/S1570-2464(07)80023-1},
	editor = {Patrick Blackburn and Johan {van Benthem} and Frank Wolter},
	issn = {1570-2464},
	pages = {1077-1148},
	publisher = {Elsevier},
	series = {Studies in Logic and Practical Reasoning},
	title = {Modal Logic for Games and Information},
	volume = {3},
	year = {2007}}

@incollection{Parikh1985,
	author = {Rohit Parikh},
	booktitle = {Topics in the Theory of Computation},
	doi = {10.1016/S0304-0208(08)73078-0},
	editor = {Marek Karplnski and Jan {van Leeuwen}},
	issn = {0304-0208},
	pages = {111-139},
	publisher = {North-Holland},
	series = {North-Holland Mathematics Studies},
	title = {The Logic of Games and Its Applications},
	volume = {102},
	year = {1985}}

@inproceedings{Parikh1983,
	address = {Berlin, Heidelberg},
	author = {Parikh, Rohit},
	booktitle = {Foundations of Computation Theory},
	doi = {10.1007/3-540-12689-9_117},
	editor = {Karpinski, Marek},
	isbn = {978-3-540-38682-7},
	pages = {347-359},
	publisher = {Springer Berlin Heidelberg},
	title = {Propositional Logics of Programs: New Directions},
	year = {1983}}

@inproceedings{KP1983,
	address = {Berlin, Heidelberg},
	author = {Koren, Tmima and Pnueli, Amir},
	booktitle = {Logics of Programs},
	doi = {10.1007/3-540-12896-4_369},
	editor = {Clarke, Edmund and Kozen, Dexter},
	isbn = {978-3-540-38775-6},
	pages = {290-312},
	publisher = {Springer Berlin Heidelberg},
	title = {There Exist Decidable Context Free Propositonal Dynamic Logics},
	year = {1984}}

@article{HPS1983,
	author = {David Harel and Amir Pnueli and Jonathan Stavi},
	doi = {10.1016/0022-0000(83)90014-4},
	issn = {0022-0000},
	journal = {Journal of Computer and System Sciences},
	number = {2},
	pages = {222-243},
	title = {Propositional dynamic logic of nonregular programs},
	volume = {26},
	year = {1983}}

@inproceedings{HPS1981,
	address = {Los Alamitos, CA, USA},
	author = {Harel, David and Pnueli, Amir and Stavi, Jonathan},
	booktitle = {2013 IEEE 54th Annual Symposium on Foundations of Computer Science},
	doi = {10.1109/SFCS.1981.38},
	issn = {0272-5428},
	month = Oct,
	pages = {310-321},
	publisher = {IEEE Computer Society},
	title = {Propositional Dynamic Logic of Context-Free Programs},
	year = {1981}}

@inproceedings{HPS1982,
	address = {Berlin, Heidelberg},
	author = {Harel, D. and Pnueli, A. and Stavi, J.},
	booktitle = {Logics of Programs},
	doi = {10.1007/BFb0025779},
	editor = {Kozen, Dexter},
	isbn = {978-3-540-39047-3},
	pages = {124-136},
	publisher = {Springer Berlin Heidelberg},
	title = {Further Results on Propositional Dynamic Logic of Nonregular Programs},
	year = {1982}}

@article{HS1996,
	author = {David Harel and Eli Singerman},
	doi = {10.1006/inco.1996.0066},
	issn = {0890-5401},
	journal = {Information and Computation},
	number = {2},
	pages = {109-118},
	title = {More on Nonregular PDL: Finite Models and Fibonacci-like Programs},
	volume = {128},
	year = {1996}}

@inproceedings{HS1995,
	author = {Harel, D. and Singerman, E.},
	booktitle = {Proceedings Third Israel Symposium on the Theory of Computing and Systems},
	doi = {10.1109/ISTCS.1995.377037},
	pages = {140-149},
	title = {More on Nonregular PDL: Expressive Power, Finite Models, Fibonacci Programs},
	year = {1995}}

@book{AB2009,
	author = {Arora, Sanjeev and Barak, Boaz},
	doi = {10.1017/CBO9780511804090},
	publisher = {Cambridge University Press},
	title = {Computational Complexity: A Modern Approach},
	year = {2009}}

@incollection{Harel1984,
	address = {Dordrecht},
	author = {Harel, David},
	booktitle = {Handbook of Philosophical Logic},
	doi = {10.1007/978-94-009-6259-0_10},
	editor = {Gabbay, D. and Guenthner, F.},
	isbn = {978-94-009-6259-0},
	pages = {497-604},
	publisher = {Springer Netherlands},
	title = {Dynamic Logic},
	volume = {Volume II: Extensions of Classical Logic},
	year = {1984}}

@article{LW2005,
	author = {Carsten Lutz and Dirk Walther},
	doi = {10.3166/jancl.15.189-213},
	journal = {Journal of Applied Non-Classical Logics},
	number = {2},
	pages = {189-213},
	publisher = {Taylor \& Francis},
	title = {PDL with Negation of Atomic Programs},
	volume = {15},
	year = {2005}}

@inproceedings{Harel1983,
	address = {Berlin, Heidelberg},
	author = {Harel, David},
	booktitle = {Foundations of Computation Theory},
	doi = {10.1007/3-540-12689-9_103},
	editor = {Karpinski, Marek},
	isbn = {978-3-540-38682-7},
	pages = {177--194},
	publisher = {Springer Berlin Heidelberg},
	title = {Recurring Dominoes: Making the Highly Undecidable Highly Understandable (Preliminary Report)},
	year = {1983}}

@inproceedings{Danecki1985,
	address = {Berlin, Heidelberg},
	author = {Danecki, Ryszard},
	booktitle = {Computation Theory},
	doi = {10.1007/3-540-16066-3_5},
	editor = {Skowron, Andrzej},
	isbn = {978-3-540-39748-9},
	pages = {34-53},
	publisher = {Springer Berlin Heidelberg},
	title = {Nondeterministic Propositional Dynamic Logic with Intersection Is Decidable},
	year = {1985}}

@article{GM2000,
	author = {Giuseppe {De Giacomo} and Fabio Massacci},
	doi = {10.1006/inco.1999.2852},
	issn = {0890-5401},
	journal = {Information and Computation},
	number = {1},
	pages = {117-137},
	title = {Combining Deduction and Model Checking into Tableaux and Algorithms for Converse-PDL},
	volume = {162},
	year = {2000}}

@inproceedings{Parikh1978,
	address = {Berlin, Heidelberg},
	author = {Parikh, Rohit},
	booktitle = {Mathematical Foundations of Computer Science 1978},
	doi = {10.1007/3-540-08921-7_88},
	editor = {Winkowski, J.},
	isbn = {978-3-540-35757-5},
	pages = {403-415},
	publisher = {Springer Berlin Heidelberg},
	title = {The Completeness of Propositional Dynamic Logic},
	year = {1978}}

@inproceedings{FL1977,
	author = {Michael J. Fischer and Richard E. Ladner},
	booktitle = {Proceedings of the Ninth Annual ACM Symposium on Theory of Computing (STOC '77)},
	doi = {10.1145/800105.803418},
	editor = {John E. Hopcroft and Emily P. Friedman and Michael A. Harrison},
	pages = {286-294},
	publisher = {ACM New York},
	title = {Propositional Modal Logic of Programs},
	year = {1977}}

@article{BHG2023,
	author = {Frank S. de Boer and Hans-Dieter A. Hiep and Stijn de Gouw},
	doi = {10.46298/entics.12297},
	eid = 5,
	issn = {2969-2431},
	journal = {Electronic Notes in Theoretical Informatics and Computer Science},
	month = {Nov},
	title = {Dynamic Separation Logic},
	volume = {Volume 3 - Proceedings of MFPS XXXIX},
	year = {2023}}

@inproceedings{Reynolds2002,
	author = {John C. Reynolds},
	booktitle = {Proceedings of the 17th IEEE Symposium on Logic in Computer Science (LICS '02)},
	doi = {10.1109/lics.2002.1029817},
	pages = {55-74},
	publisher = {IEEE Computer Society},
	title = {Separation Logic: A Logic for Shared Mutable Data Structures},
	year = {2002}}

@inproceedings{Atkey2010,
	address = {Berlin, Heidelberg},
	author = {Atkey, Robert},
	booktitle = {Programming Languages and Systems},
	doi = {10.1007/978-3-642-11957-6_6},
	editor = {Gordon, Andrew D.},
	isbn = {978-3-642-11957-6},
	pages = {85-103},
	publisher = {Springer Berlin Heidelberg},
	title = {Amortised Resource Analysis with Separation Logic},
	year = {2010}}

@inproceedings{Floyd1967,
	address = {Providence, RI},
	author = {Robert W. Floyd},
	booktitle = {Proceedings of the American Mathematical Society Symposia on Applied Mathematics},
	doi = {10.1090/psapm/019/0235771},
	pages = {19-31},
	publisher = {American Mathematical Society},
	title = {Assigning Meanings to Programs},
	volume = {19},
	year = {1967}}

@inproceedings{Pratt1976,
	address = {Los Alamitos, CA, USA},
	author = {Pratt, Vaughan R.},
	booktitle = {17th Annual Symposium on Foundations of Computer Science (SFCS 1976)},
	doi = {10.1109/SFCS.1976.27},
	issn = {0272-5428},
	month = Oct,
	pages = {109-121},
	publisher = {IEEE Computer Society},
	title = {Semantical Considerations on Floyd-Hoare Logic},
	year = {1976}}

@book{NN2007,
	author = {Hanne {Riis Nielson} and Flemming Nielson},
	doi = {10.1007/978-1-84628-692-6},
	publisher = {Springer},
	title = {Semantics with Applications: An Appetizer},
	year = {2007}}

@inproceedings{CHRS2014,
	address = {New York, NY, USA},
	author = {Carbonneaux, Quentin and Hoffmann, Jan and Ramananandro, Tahina and Shao, Zhong},
	booktitle = {Proceedings of the 35th ACM SIGPLAN Conference on Programming Language Design and Implementation},
	doi = {10.1145/2594291.2594301},
	isbn = {9781450327848},
	location = {Edinburgh, United Kingdom},
	numpages = {12},
	pages = {270-281},
	publisher = {Association for Computing Machinery},
	series = {PLDI '14},
	title = {End-to-end Verification of Stack-Space Bounds for C Programs},
	year = {2014}}

@inproceedings{CHS2015,
	address = {New York, NY, USA},
	author = {Carbonneaux, Quentin and Hoffmann, Jan and Shao, Zhong},
	booktitle = {Proceedings of the 36th ACM SIGPLAN Conference on Programming Language Design and Implementation},
	doi = {10.1145/2737924.2737955},
	isbn = {9781450334686},
	location = {Portland, OR, USA},
	numpages = {12},
	pages = {467-478},
	publisher = {Association for Computing Machinery},
	series = {PLDI '15},
	title = {Compositional Certified Resource Bounds},
	year = {2015}}

@article{BV2001,
	author = {Philippe Balbiani and Dimiter Vakarelov},
	doi = {10.3233/fun-2001-45302},
	journal = {Fundamenta Informaticae},
	number = {3},
	pages = {173-194},
	title = {Iteration-free PDL with Intersection: A Complete Axiomatization},
	volume = {45},
	year = {2001}}

@article{BV2003,
	author = {Philippe Balbiani and Dimiter Vakarelov},
	doi = {10.3166/jancl.13.231-276},
	journal = {Journal of Applied Non-classical Logics},
	number = {3-4},
	pages = {231-276},
	title = {PDL with Intersection of Programs: A Complete Axiomatization},
	volume = {13},
	year = {2003}}

@inproceedings{GLL2007,
	author = {Stefan G\"oller and Markus Lohrey and Carsten Lutz},
	booktitle = {FOSSACS 2007},
	doi = {10.1007/978-3-540-71389-0_15},
	editor = {H. Seidl},
	pages = {198-212},
	publisher = {Springer-Verlag},
	series = {LNCS},
	title = {{PDL} with Intersection and Converse Is 2{EXP}-Complete},
	volume = {4423},
	year = {2007}}

@inproceedings{Lutz2005,
	author = {Carsten Lutz},
	booktitle = {CSL 2005},
	doi = {10.1007/11538363_29},
	editor = {L. Ong},
	pages = {413-427},
	publisher = {Springer-Verlag},
	series = {LNCS},
	title = {{PDL} with Intersection and Converse Is Decidable},
	volume = {3634},
	year = {2005}}

@article{Nielson1987,
	author = {Hanne {Riis Nielson}},
	doi = {10.1016/0167-6423(87)90029-3},
	issn = {0167-6423},
	journal = {Science of Computer Programming},
	number = {2},
	pages = {107-136},
	title = {A {Hoare}-Like Proof System for Analysing the Computation Time of Programs},
	volume = {9},
	year = {1987}}

@inproceedings{HN2018,
	address = {Cham},
	author = {Haslbeck, Maximilian P. L. and Nipkow, Tobias},
	booktitle = {Tools and Algorithms for the Construction and Analysis of Systems},
	doi = {10.1007/978-3-319-89960-2_9},
	editor = {Beyer, Dirk and Huisman, Marieke},
	isbn = {978-3-319-89960-2},
	pages = {155-171},
	publisher = {Springer International Publishing},
	title = {Hoare Logics for Time Bounds},
	year = {2018}}

@article{Hoare1969,
	author = {Hoare, C. A. R.},
	doi = {10.1145/363235.363259},
	issn = {0001-0782},
	journal = {Communications of the ACM},
	month = oct,
	number = {10},
	pages = {576-580},
	title = {An Axiomatic Basis for Computer Programming},
	volume = {12},
	year = {1969}}

@article{FL1979,
	author = {Michael J. Fischer and Richard E. Ladner},
	doi = {10.1016/0022-0000(79)90046-1},
	journal = {Journal of Computer and System Sciences},
	month = {apr},
	number = {2},
	pages = {194-211},
	title = {Propositional Dynamic Logic of Regular Programs},
	volume = {18},
	year = {1979}}

@article{BP1981,
	author = {Francine Berman and Michael Paterson},
	doi = {10.1016/0304-3975(81)90102-X},
	issn = {0304-3975},
	journal = {Theoretical Computer Science},
	number = {3},
	pages = {321-328},
	title = {Propositional Dynamic Logic Is Weaker without Tests},
	volume = {16},
	year = {1981}}

@article{BFL2019,
	author = {Balbiani, Philippe and Fern{\'a}ndez-Duque, David and Lorini, Emiliano},
	doi = {10.1007/s11225-018-9798-4},
	isbn = {1572-8730},
	journal = {Studia Logica},
	number = {3},
	pages = {457-488},
	title = {The Dynamics of Epistemic Attitudes in Resource-Bounded Agents},
	volume = {107},
	year = {2019}}

@inproceedings{DGG2024,
	address = {Richland, SC},
	author = {Dolgorukov, Vitaliy and Galimullin, Rustam and Gladyshev, Maksim},
	booktitle = {Proceedings of the 23rd International Conference on Autonomous Agents and Multiagent Systems},
	doi = {10.65109/hemv3175},
	isbn = {9798400704864},
	location = {Auckland, New Zealand},
	numpages = {9},
	pages = {481--489},
	publisher = {International Foundation for Autonomous Agents and Multiagent Systems},
	series = {AAMAS '24},
	title = {Dynamic Epistemic Logic of Resource Bounded Information Mining Agents},
	year = {2024}}

@inproceedings{ALNR2010,
	address = {Richland, SC},
	author = {Alechina, Natasha and Logan, Brian and Nga, Nguyen Hoang and Rakib, Abdur},
	booktitle = {Proceedings of the 9th International Conference on Autonomous Agents and Multiagent Systems: Volume 1},
	doi = {10.65109/yndl9311},
	isbn = {9780982657119},
	location = {Toronto, Canada},
	pages = {481-488},
	publisher = {International Foundation for Autonomous Agents and Multiagent Systems},
	series = {AAMAS '10},
	title = {Resource-Bounded Alternating-Time Temporal Logic},
	year = {2010}}

\end{document}